\documentclass[aps,prd,10pt,reprint,floatfix,nofootinbib,amsmath,amssymb]{revtex4-2}

\usepackage{graphicx}
\usepackage{microtype}
\usepackage[colorlinks=true, linkcolor=blue!70!black,
            citecolor=blue!70!black, urlcolor=blue!70!black]{hyperref}
\usepackage{orcidlink}
\hypersetup{pdftitle={Exothermic inelastic dark matter and the LZ 248 keV nuclear recoil},pdfauthor={I. V. Voronchikhin and D. V. Kirpichnikov}}

\begin{document}
\lefthyphenmin=3
\righthyphenmin=3

\newcommand{\GeV}{\,\mathrm{GeV}}
\newcommand{\keV}{\,\mathrm{keV}}
\newcommand{\MeV}{\,\mathrm{MeV}}
\newcommand{\second}{\,\mathrm{s}}
\newcommand{\cm}{\,\mathrm{cm}}
\newcommand{\kms}{\,\mathrm{km\,s^{-1}}}

\title{Exothermic LZ event, inelastic Majorana dark matter,
and the spin-0 portal}

\author{I.~V.~Voronchikhin \orcidlink{0000-0003-3037-636X}}
\email[\textbf{e-mail}: ]{i.v.voronchikhin@gmail.com}
\affiliation{Institute for Nuclear Research, 117312 Moscow, Russia}
\affiliation{ Tomsk Polytechnic University, 634050 Tomsk, Russia}

\author{D.~V.~Kirpichnikov \orcidlink{0000-0002-7177-077X}}
\email[\textbf{e-mail}: ]{dmbrick@gmail.com}
\affiliation{Institute for Nuclear Research, 117312 Moscow, Russia}

\begin{abstract}
We study whether exothermic scattering $\chi_2 A \to \chi_1 A$ can
account for LZ230616, the high-energy nuclear-recoil candidate reported by
the LUX-ZEPLIN (LZ) Collaboration. For a scalar-portal benchmark with
two Majorana states, we estimate the thermal relic abundance and the
two-photon decay width of the excited state. We compute the xenon recoil
spectrum in the standard halo model and fit the scalar mixing parameter
$\mu=\sin^2\theta$ using an extended unbinned likelihood with a Gaussian constraint
on the background normalization. At the reference splitting the recoil
band lies inside the analysis window. The best fit corresponds to roughly
one expected signal event, and a toy Monte Carlo simulation indicates a
$2.6$--$2.9\sigma$ local excess over the background-only hypothesis. For larger splittings
the recoil band shifts above the region of highest acceptance, and the
preferred mixing rises accordingly.
\end{abstract}

\maketitle

\begin{figure*}[t]
  \centering
  \setlength{\tabcolsep}{2pt}
  \begin{tabular}{cccc}
    \includegraphics[height=3.35cm]{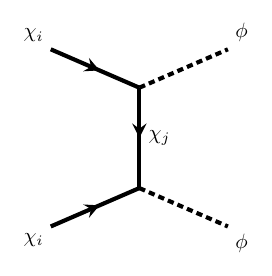} &
    \includegraphics[height=3.12cm]{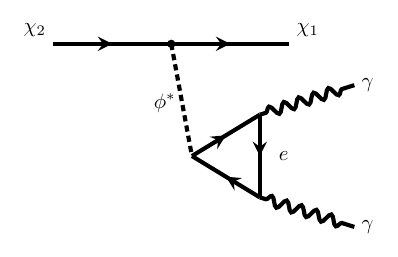} &
    \includegraphics[height=2.32cm]{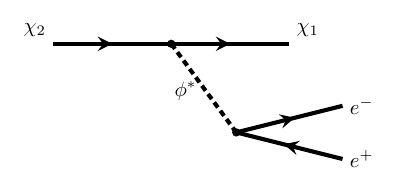} &
    \includegraphics[height=2.44cm]{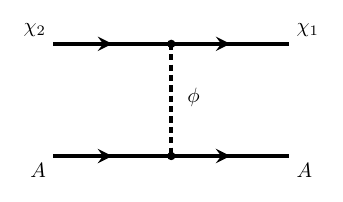}\\[1pt]
    (a) & (b) & (c) & (d)
  \end{tabular}
  \caption{Leading processes of the scalar-portal two-state model.
  (a) $p$-wave annihilation $\chi_i\chi_i\to\phi\phi$ through
  virtual $\chi_j$ exchange, which sets the thermal relic abundance
  (Sec.~\ref{sec:relic}); (b) dominant decay
  $\chi_2\to\chi_1\gamma\gamma$ through an off-shell scalar
  $\phi^*$, with the $\phi^*\to\gamma\gamma$ width
  $\Gamma_{\phi^*\to\gamma\gamma}\simeq
  \sin^2\theta\,\alpha^2 k^3/(16\pi^3 v^2)$ induced by an
  electron loop (Sec.~\ref{sec:relic}); (c) Dalitz decay
  $\chi_2\to\chi_1\phi^*$ with $\phi^*\to e^+e^-$, kinematically
  closed for $\delta<2m_e$; (d) exothermic scattering
  $\chi_2 A\to\chi_1 A$ on a nucleus $A$ through $\phi$
  exchange, the process searched for by LZ (Sec.~\ref{sec:lz}).}
  \label{fig:diagrams}
\end{figure*}

\section{Introduction}
\label{sec:intro}

The LUX-ZEPLIN (LZ) Collaboration reported a search for dark
matter (DM) particle interactions in an extended nuclear-recoil (NR) energy
window, covering recoils far above the analysis threshold of the standard
searches for weakly interacting massive particles~\cite{lz2026}. In an exposure $M=2.84$ tonne-years, a single high-energy
candidate event, LZ230616, was observed with a reconstructed recoil energy
$E'_1$ of about 248 keV. LZ estimates a background $B=0.0106\pm0.0008$ events
in the high-energy region $S1_c>500$ photons detected (phd)
that contains the candidate~\cite{lz2026}. A recoil of this energy
in xenon requires a momentum transfer $q\simeq246\MeV$, which is
difficult to achieve with light DM in elastic scattering.

Two-state inelastic DM provides an additional source of recoil energy
through the transition $\chi_2 A\to\chi_1 A$ between nearly degenerate
components~\cite{exo,idmeft,bench}. For a splitting of several hundred
keV, the energy released in this transition can produce a 248 keV
recoil even at low speeds~\cite{dimauro_edge,baer_exo,delima_exo}.
The sensitivity to the high-velocity tail depends on the masses and
on the direction of the transition~\cite{fan_iDM,su_cresst}.
Models proposed for the event include
Higgs-portal inelastic scalars~\cite{hooper_krnjaic,roy_zupan,okada_bl},
scalar mediators with nonstandard Yukawa structure~\cite{de_scalar},
inelastic scalars with a scalar mediator and the corresponding
direct-detection constraints~\cite{voronchikhin_dd},
radion-portal pseudo-Majorana DM~\cite{leng_radion},
and models tying the splitting to the neutrino-mass
sector~\cite{borah_rndm,das_siidm,paul_t2s}. We study an effective
scalar portal with a pseudoscalar transition coupling $g_{12}$
between two Majorana states and a Higgs-mixed scalar mediator.
References~\cite{bench,ghorbani_2f} discuss related realizations.

Other interpretations involve
flavor-dependent, $B-L$, or baryonic gauge interactions~\cite{okada_bl,lee_flav,kumar_ubl,dimuro_ub,du_pdub,he_q1q2},
hidden $U(1)$ inelastic scalars~\cite{das_hidden}, singlet-doublet
fermions and scalars~\cite{borah_sdferm,bandy_sd}, dark-photon inelastic
DM~\cite{yamashita_dp}, dark QCD~\cite{sannino_qcd}, freeze-in and
coscattering scenarios with characteristic photon
signatures~\cite{krnjaic_xray,caboalmeida_fi,lee_mixsupp,yang_55gev,gemmell26},
and magnetic transition dipoles~\cite{he_mdim}. Axion- and
ALP-mediated transitions~\cite{unwin_axion,yuan_alp} and an inelastic
ALP dark-photon transition mediated by photon exchange~\cite{wang_alpdp}
are also considered. Both endothermic and
exothermic scattering on xenon have been studied in simplified
models~\cite{huang_endo,okada_zp,jhoa_parent,jhoa_decay,deka_exodp}.
A boosted population can also generate a 248 keV
recoil~\cite{kannike_boost,alhazmi_boost,heik_boost,chauhan_boost,liang_dipole}.
Reference~\cite{mahapatra_disc} discusses how to distinguish this
possibility from inelastic scattering. Other proposals include atmospheric
neutrino upscattering~\cite{jeesun_nu,brdar_nu}, neutron disappearance and
neutron-pair annihilation~\cite{aghai_neutron,lee_npaa}, and primordial black
hole evaporation~\cite{kalita_pbh}. The event has also motivated studies
of Higgsinos, inert doublets, and related scenarios~\cite{bisal_gnmssm,wu_higgsino,rodd_sideband,lee_anom,murayama_inert,biondini_loopy}.

For any fixed signal spectrum, the statistical question is how often
background alone would give a test statistic at least as large as
the observed value. LZ evaluated the local significance for several
nonrelativistic effective operators and for inelastic scattering
in the standard halo model (SHM)~\cite{lz2026}.
The nonrelativistic operator basis itself was systematized in
Refs.~\cite{nreft1,nreft2}, with the quark- and gluon-level
interactions matched onto nucleon currents and nuclear responses in
Refs.~\cite{bishara_nreft,dent_nreft}. The complementarity of the
different experimental probes of this basis is analyzed in
Ref.~\cite{brenner_complementarity}.
Subsequent work explored the impact of perturbations of the local velocity
distribution, in particular an admixture from the Large Magellanic
Cloud~\cite{lmclandscape} and two-state halo
models~\cite{oliveira_halo,mccabe_seasonal}. Close to a kinematic
endpoint, the inferred significance can depend sensitively on both
the operator and the high-velocity tail~\cite{lmclandscape}. Dedicated
tests of the inelastic interpretation with other target
elements~\cite{graham_he,baer_argon}, xenon excitation~\cite{gu_xenon},
sideband data~\cite{delepine_sb}, and solar-capture
constraints~\cite{dimuro_solar,ghosh_solar,girmohanta_env}, as well as
collider and lepton fixed-target
prospects~\cite{maier_fcc,anwar_lhc,voronchikhin_ft}, provide complementary tests.

We use the single-event likelihood of Ref.~\cite{lmclandscape}
to determine how the splitting affects the inferred scalar mixing
and the local significance for this effective interaction~\cite{bench}. We
profile the background normalization and determine the distribution of the likelihood ratio with Monte Carlo simulations. We restrict the halo
to the SHM and take the parameter of interest to be $\mu=\sin^2\theta$, where $\theta$
is the scalar--Higgs mixing angle. We hold the remaining benchmark parameters
fixed.

The paper is organized as follows. Section~\ref{sec:bench} defines the
benchmark and the nucleon-level couplings. Section~\ref{sec:relic} derives the
$p$-wave freeze-out estimate and the $\chi_2\to\chi_1\gamma\gamma$ decay
width. Section~\ref{sec:lz} computes the exothermic xenon recoil spectrum in
the SHM. Section~\ref{sec:stats} presents the profile likelihood ratio analysis
and the local significance of the event, and Sec.~\ref{sec:results}
collects the results for the two splittings.

\section{Benchmark setup} 
\label{sec:bench}

We consider two nearly degenerate Majorana states coupled to
Standard Model (SM) fermions through a scalar portal. In four-component
notation~\cite{Martin,dreiner_haber_martin}, the relevant terms are
\begin{equation}
\begin{aligned}
 \mathcal L \supset{}& \frac{1}{2}\sum_{i=1,2}\overline{\chi}_i
 (i\gamma^\mu\partial_\mu-m_{\chi_i})\chi_i\\
 &+\frac{1}{2}(\partial_\mu\phi)^2-\frac{1}{2}m_\phi^2\phi^2
 +i g_{12}\phi\overline{\chi}_2\gamma_5\chi_1 .
\end{aligned}
\end{equation}
Following the minimal inelastic two-state scenario of
Ref.~\cite{bench}, we define the positive mass splitting and the
average mass by
\begin{equation}
\delta  = m_{\chi_2} - m_{\chi_1}, 
\qquad m_{\chi_{2,1}} = m_\chi \pm \delta/2 .
\end{equation}

Figure~\ref{fig:diagrams} summarizes the processes that enter the
relic abundance, the decay of the excited state, and the recoil signal.

Mixing with the Higgs boson induces the interaction
\begin{equation}
\mathcal L\supset
-\sum_f \sin\theta \frac{m_f}{v}  \phi  \, \bar{f} f.
\label{eq:SMcoupling}
\end{equation}
Here $v$ is the electroweak vacuum expectation value. At low
momentum transfer, the light-quark scalar operators with $q=u,d,s$
match onto nucleon operators according to~\cite{fn}
\begin{equation}
\langle N | \bar{q} q |N \rangle \to \frac{m_N}{m_q} f^{(N)}_{Tq} \bar{N} N, 
\end{equation}
where $N=p,n$ and $f^{(N)}_{Tq}$ is the scalar mass fraction.
For heavy quarks $Q=c,b,t$, the leading contribution is
\begin{equation}
\langle N | \bar{Q} Q |N \rangle \to \frac{m_N}{m_Q} \frac{2}{27} f^{(N)}_{TG} \bar{N} N, 
\end{equation}
where $f^{(N)}_{TG}$ denotes the gluon mass fraction.
Writing $\lambda_N$ for the coupling magnitude, we obtain
\begin{equation}
\mathcal{L} \supset -\sum_{N=p,n} \lambda_N \, \phi \bar{N} N 
\end{equation}
with
\begin{equation}
\begin{aligned}
\lambda_N &= \sum_{q=u,d,s} c_q \frac{m_N}{m_q} f^{(N)}_{Tq} +
     \sum_{Q=c,b,t} c_Q \frac{m_N}{m_Q} \frac{2}{27} f^{(N)}_{TG},\\
f^{(N)}_{TG} &= 1-\sum_{q=u,d,s} f^{(N)}_{Tq},\qquad
c_{q,Q} = \sin\theta\,\frac{m_{q,Q}}{v}.
\end{aligned}
\label{eq:lambdaN}
\end{equation}

\begin{table}[!t]
\caption{Scalar nucleon mass fractions adopted for the
benchmark~\cite{fn}.}
\label{tab:scalFF}
\centering
\setlength{\tabcolsep}{6pt}
\begin{tabular}{@{}ccc@{}}
\hline
\hline
$q$ & $f^{(n)}_{Tq}$ & $f^{(p)}_{Tq}$ \\
\hline
$u$ & 0.014 & 0.020 \\
$d$ & 0.036 & 0.026 \\
$s$ & 0.118 & 0.118 \\
\hline
\hline
\end{tabular}
\end{table}
The inputs in Table~\ref{tab:scalFF} give the nearly isoscalar coupling
$\lambda \simeq \lambda_p \simeq \lambda_n \simeq  1.3\times 10^{-3} \sin \theta$. 

\section{Relic abundance and excited-state lifetime}
\label{sec:relic}

For $m_\chi>m_\phi$ we estimate the thermal relic abundance by
retaining the $p$-wave annihilation channels
$\chi_i\chi_i\to\phi\phi$ of Fig.~\ref{fig:diagrams}a. To leading order in $v_{\rm rel}$,
\begin{equation}
\begin{split}
\sigma_{ii} v_{\text{rel}} & \simeq b_{ii} v_{\text{rel}}^2 + O(v_{\text{rel}}^4), \\
b_{ii} &= \frac{g_{12}^4 (1-z^2)^{5/2}}{24\pi m_\chi^2(2-z^2)^4},
\quad z=\frac{m_\phi}{m_\chi}.
\end{split} 
\end{equation}
In particular, \(b_{ii} \to g_{12}^4/(384 \pi m_\chi^2)\) for \(z \to 0\).
With equal populations at freeze-out, the standard weighting
$\sigma_{\text{eff}} = \sum_{ij} f_i f_j \sigma_{ij}$~\cite{gs} gives
\begin{equation}
b_{\text{eff}} = \frac{b_{11} + b_{22}}{4} \simeq \frac{b_{ii}}{2}, \quad \langle \sigma_{\text{eff}} v \rangle = \frac{6 b_{\text{eff}}}{x}, 
\end{equation}
where \(x = m_\chi/T\). We calculated this cross section with the
\textsc{FeynCalc} package~\cite{feyncalc,feyncalc2} for Wolfram
Mathematica~\cite{mathematica}. The coefficient
$b_{ii}$ agrees term by term with Appendix~A, Eq.~(28), of
Ref.~\cite{diaz_saez} after identifying its physical pseudoscalar
vertex $g_\psi$ with $g_{12}$ and its scalar mass with $m_\phi$. 

\begin{figure}[!t]
  \centering
  \includegraphics[width=\columnwidth]{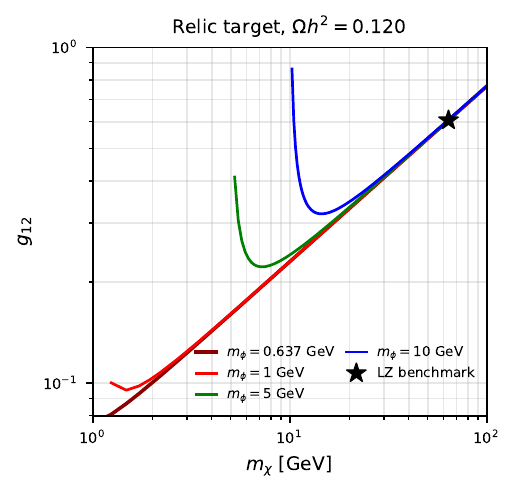}
  \caption{Thermal reference curves in the $(m_\chi,g_{12})$ plane
  for $m_\phi=0.637,\,1,\,5,\,10\GeV$ and a target abundance of
  $\Omega_\chi h^2=0.120$. The condition $m_\chi>m_\phi$ truncates
  the curves on the left. The star marks the fixed benchmark point
  $m_\chi=63.67\GeV$, $g_{12}=0.6067$ of Eq.~\eqref{eq:bench}.}
  \label{fig:relic-target}
\end{figure}

We use the conventional semianalytic freeze-out relations~\cite{gs,gg}
\begin{equation}
x_{\rm FO} \simeq \ln \left[
\frac{0.038\,g_{\rm tot} M_{\rm Pl} m_\chi (6 b_{\rm eff}/x_{\rm FO})}
{\sqrt{g_{*\rho}}\sqrt{x_{\rm FO}}} \right],
\end{equation}
\begin{equation}
J = \frac{3 b_{\text{eff}}}{x_{\rm FO}^2}, \qquad \Omega_\chi h^2 = \frac{1.07 \times 10^9 \text{ GeV}^{-1}}{M_{\text{Pl}} (g_{*s}/\sqrt{g_{*\rho}}) J}. 
\end{equation}
Here $g_{\rm tot}=4$, $M_{\rm Pl}=1.2209\times10^{19}\GeV$, and
$g_{*\rho}\simeq g_{*s}\simeq86.25$. We take
$\Omega_\chi h^2=0.120$ as the cosmological reference~\cite{planck}.
These equations are solved iteratively, since $x_{\rm FO}$ appears on
both sides of its defining relation: for each fixed $m_\phi$ we iterate
until convergence and extract the coupling that reproduces the observed
density, which yields the dependence of $g_{12}$ on $m_\chi$.
Figure~\ref{fig:relic-target} shows the resulting reference curves used
to select the benchmark. We keep $g_{12}$ fixed in the recoil analysis.

For $\delta\ll m_\phi$, following Ref.~\cite{krnjaic_xray}, the
two-photon width of the excited state, Fig.~\ref{fig:diagrams}b,
factorizes through a virtual scalar of invariant mass $k$,
\begin{equation}
\Gamma_{\chi_2\to\chi_1\gamma\gamma}\simeq
\frac{1}{\pi}\int_0^{\delta^2}\!\frac{d k^2\,k}{m_\phi^4}
\Gamma_{\chi_2\to\chi_1\phi^*}\Gamma_{\phi^*\to\gamma\gamma}(k),
\end{equation}
where we adopt the following low-energy approximation for the two
partial widths (see Refs.~\cite{winklmeier19,feruglio} for the scalar decay),
\begin{equation}
\begin{aligned}
\Gamma_{\chi_2\to\chi_1\phi^*} &\simeq \frac{g_{12}^2}{8\pi}
\frac{(\delta^2-k^2)^{3/2}}{m_\chi^2},\\
\Gamma_{\phi^*\to\gamma\gamma} &\simeq
\frac{\sin^2\theta\,\alpha^2}{16\pi^3 v^2}k^3 .
\end{aligned}
\end{equation}
Integrating over $k^2$ gives
\begin{equation}
\Gamma_{\chi_2 \to \chi_1\gamma \gamma} \simeq   \frac{ \alpha^2  g_{12}^2 \sin^2 \theta\,\, \delta^9 }{2520 \pi^5 m_{\phi}^4 m_{\chi} ^2 v^2}.
\end{equation}

In terms of the reference scales,
\begin{equation}
\begin{aligned}
\Gamma_{\chi_2\to\chi_1\gamma\gamma}
&\simeq\frac{1}{5.7\times10^{21}\second}
\left(\frac{0.1\GeV}{m_\phi}\right)^4\!
\left(\frac{\sin\theta}{10^{-3}}\right)^2\\
&\quad\times\left(\frac{g_{12}}{0.5}\right)^2\!
\left(\frac{1\GeV}{m_\chi}\right)^2\!
\left(\frac{\delta}{7\times10^{-4}\GeV}\right)^9 .
\end{aligned}
\end{equation}

For both components to survive until today, we require the mean
lifetime $\tau_{\chi_2}=1/\Gamma_{\chi_2\to\chi_1\gamma\gamma}$ to
exceed the age of the Universe, $\tau_U = 4.3\times10^{17}\second$; a
two-component structure with a quasi-stable excited state of this
kind is also central to the phenomenology of Ref.~\cite{gemmell26}.
We consider splittings of several hundred keV up to 1 MeV,
below the $e^+e^-$ threshold $\delta=2m_e$ of Fig.~\ref{fig:diagrams}c. Since $\delta\ll T_{\rm FO}$,
the two states are nearly equally populated at chemical freeze-out.
We assume that the fractions remain $f_1\simeq f_2\simeq1/2$
in the present halo~\cite{endo2026}. A numerical evaluation confirms that the
endothermic contribution is subdominant to the exothermic
one~\cite{endo2026}.

\section{Exothermic scattering in xenon}
\label{sec:lz}

For the exothermic transition $\chi_2 A\to\chi_1 A$ of
Fig.~\ref{fig:diagrams}d, the recoil energy satisfies $E_R\ll m_A$. The momentum transfer then obeys
\begin{equation}
q^2 \simeq 2m_A E_R .
\label{eq:q2NR}
\end{equation}
The reduced mass of the $\chi_2$--nucleus system is
\begin{equation}
\mu_A = \frac{m_{\chi_2}  m_A}{m_{\chi_2} +m_A}.
\label{eq:muA}
\end{equation}
In the rate calculation we neglect $\delta/2$ relative to $m_\chi$
in the mass of the incoming particle. Energy and momentum conservation give the minimum laboratory
speed required to produce a recoil of energy $E_R$~\cite{exo,idmeft},
\begin{equation}
v_{\min}(E_R)
= \left|- \frac{\delta}{q} + \frac{q}{2\mu_A}\right|,
\qquad q=\sqrt{2m_AE_R}.
\label{eq:vmin}
\end{equation}
The first term reflects the energy released in the transition.
The second is the usual elastic recoil term. At fixed speed $v$,
the recoil energy lies between
\begin{equation}
E_R^\pm(v)
= \frac{\mu_A^2}{2m_A}
\left(\sqrt{v^2+\frac{2\delta}{\mu_A}} \pm v \right)^2 .
\label{eq:ERpm}
\end{equation}

For proton and neutron form factors normalized to unity at $q=0$,
the differential cross section is
\begin{equation}
\begin{aligned}
\frac{d\sigma}{dE_R}
&=\frac{m_A}{2\pi v^2}
\frac{g_{12}^2 q^2}{4m_\chi^2(q^2+m_\phi^2)^2}\\
&\quad\times\left|\lambda_p Z F_p(q)
+\lambda_n(A-Z) F_n(q)\right|^2 .
\end{aligned}
\label{eq:main-F}
\end{equation}
In the isoscalar limit with $F_p=F_n=F$,
\begin{equation}
\frac{d\sigma}{dE_R}
=
\frac{m_A}{2\pi v^2}
\frac{(g_{12})^2q^2A^2\lambda^2}
{4m_\chi^2(q^2+(m_{\phi})^2)^2}
|F(q)|^2 .
\label{eq:main-iso}
\end{equation}
Eq.~\eqref{eq:main-iso} is in agreement with the result of
Ref.~\cite{nreft2} for $m_\phi = 0$. The momentum dependence of the
interaction is proportional to
$q^2$ for $q\ll m_\phi$ and to $1/q^2$ for $q\gg m_\phi$.
For the nuclear response we use the Helm form factor~\cite{helm}
\begin{equation}
\begin{gathered}
F(q)=\frac{3j_1(qR)}{qR}\,e^{-(qs)^2/2},\qquad
R=\sqrt{R_A^2-5s^2},\\
R_A=1.2\,A^{1/3}\ \mathrm{fm},\qquad s=0.5\ \mathrm{fm},
\end{gathered}
\label{eq:Helm}
\end{equation}
with $q$ expressed in $\mathrm{fm}^{-1}$. 

The corresponding exothermic event rate per unit detector mass per unit recoil
energy is
\begin{equation}
\frac{dR}{dE_R}
=
N_T\,\frac{\rho_\chi f_2}{m_\chi}
\int\limits_{v>v_{\rm min}} d^3{\mathbf v}\,f(\mathbf v)\,
v\,\frac{d\sigma}{dE_R},
\label{eq:rate}
\end{equation}
where $N_T$ is the number of target nuclei per unit mass,
$\rho_\chi$ is the local density of DM and $f(\mathbf v)$ is the
normalized velocity distribution in the lab frame. 
We use the SHM~\cite{DrukierFreeseSpergel},
\begin{equation}
f(\mathbf v) \propto 
e^{-(\mathbf v+\mathbf v_E)^2/v_0^2}
\Theta\!\left(v_{\rm esc}-|\mathbf v+\mathbf v_E|\right),
\label{eq:shm}
\end{equation}
normalized by $\int d^3\mathbf v\,f(\mathbf v)=1$. Here
$\mathbf v$ is the laboratory velocity of the DM particle,
$\mathbf v+\mathbf v_E$ is its Galactic velocity, and $\mathbf v_E$
is the Earth's velocity in the Galactic frame. We use the local
density, circular speed, escape speed, and Earth speed
\begin{equation}
\begin{aligned}
\rho_\chi&=0.3\GeV\cm^{-3}, & v_0&=220\kms,\\
v_{\rm esc}&=540\kms, & v_E&=232\kms .
\end{aligned}
\label{eq:shmparams}
\end{equation}
The mean inverse speed is
\begin{equation}
\eta(v_{\min})=\int_{v>v_{\min}}\!d^3\mathbf v\,
\frac{f(\mathbf v)}{v}.
\end{equation}
The velocities are in units of \(c\), with
\begin{equation}
v_{\max}=v_{\rm esc}+v_E .
\end{equation}

Defining
\begin{equation}
z = \frac{v_{\text{esc}}}{v_0}, \quad N_{\text{esc}} = \text{erf}(z) - \frac{2}{\sqrt{\pi}} z e^{-z^2}, 
\end{equation}
and writing $x_\pm=(v\pm v_E)/v_0$, $y=v_E/v_0$, and
$K=2 e^{-z^2}/\sqrt{\pi}$, we obtain
\begin{equation}
\begin{aligned}
2N_{\rm esc}v_E\,\eta(v)&=
\begin{cases}
\operatorname{erf}(x_+)-\operatorname{erf}(x_-)-2Ky, & \text{I},\\
\operatorname{erf}(z)-\operatorname{erf}(x_-)-K(z-x_-), & \text{II},\\
0,& \text{III}.
\end{cases}
\end{aligned}
\end{equation}
The three ranges are (I) $0\le v<v_{\rm esc}-v_E$,
(II) $v_{\rm esc}-v_E\le v<v_{\max}$, and (III) $v\ge v_{\max}$.

For the numerical analysis we fix the remaining parameters to the reference benchmark
\begin{equation}
m_\chi = 63.67\GeV,\ m_\phi = 0.637\GeV,\ g_{12} = 0.6067\,,
\label{eq:bench}
\end{equation}
with the reference splitting $\delta=699\keV$, considered throughout
together with a $\delta=1\MeV$ variant, and $\lambda=1.3\times10^{-3}
\sin\theta$. The parameter of interest $\mu=\sin^2\theta$ is varied.

\section{Profile likelihood analysis of LZ230616}
\label{sec:stats}

\subsection{Observed event spectrum}
\label{subsec:spectrum}

\begin{figure}[!t]
  \centering
  \includegraphics[width=\columnwidth]{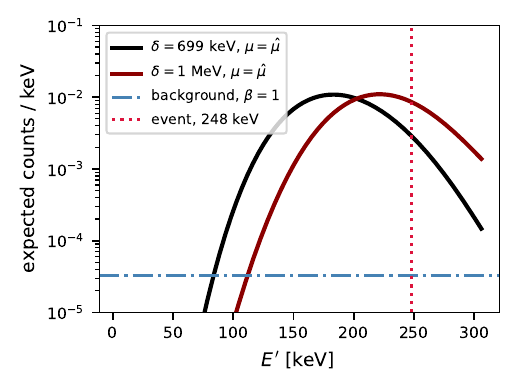}
  \caption{Reconstructed spectra $\mathrm{d}N/\mathrm{d}E'$ at the
  respective best fits for $\delta=699\keV$ (black) and $1\MeV$
  (red). The vertical dotted line marks LZ230616. The dash-dotted
  line gives the flat background $B/\Delta E'$ at $\beta=1$.
  Each signal curve integrates to approximately one event over the
  analysis window after applying Eq.~\eqref{eq:obs}.}
  \label{fig:spec}
\end{figure}

In a xenon time projection chamber the reconstructed energy $E'$
is inferred from the scintillation (S1) and ionization (S2) signals.
For a recoil of true energy $E_R$, we model the response by a
Gaussian~\cite{lmclandscape},
\begin{equation}
\begin{aligned}
G(E',E_R)&=\frac{1}{\sqrt{2\pi}\,\sigma(E_R)}
\exp\!\left[-\frac{(E'-E_R)^2}{2\,\sigma(E_R)^2}\right],\\
\sigma(E_R)&=E_R\sqrt{\frac{a^2}{E_R}+b^2+c^2}\,,
\end{aligned}
\label{eq:res}
\end{equation}
with $a=0.575\keV^{1/2}$, $b=0.0832$ and $c=0.1$, so that
$\sigma(248\keV)\simeq 33\keV$ in agreement with the quoted
$248\pm23^{\rm stat}\pm23^{\rm sys}\keV$ of the event~\cite{lz2026}.
Selection effects are described by the efficiency $\varepsilon(E_R)$, the
probability that a recoil of energy $E_R$ passes the trigger, threshold and
analysis cuts. The analysis region of interest (ROI) adopted in the
statistical analysis of Ref.~\cite{lmclandscape} extends from the trigger
threshold to the nuclear-recoil energy $E_{\rm high}$. We model the
selection by the step window
\begin{equation}
\varepsilon(E_R) = \Theta(E_R - E_{\rm low})\,
\Theta(E_{\rm high} - E_R)\,,
\end{equation}
with $E_{\rm low}=5.4\keV$ and $E_{\rm high}=270\keV$, whose edges
coincide with the half-efficiency points of the measured trigger
efficiency.
The reconstructed spectrum is then
\begin{equation}
\frac{\mathrm{d}R}{\mathrm{d}E'}
= \sum_{T}\int_0^{\infty}\!\mathrm{d}E_R\;
\frac{\mathrm{d}R_T}{\mathrm{d}E_R}\,
G(E',E_R)\,\varepsilon(E_R)\,,
\label{eq:obs}
\end{equation}
where $\mathrm{d}R_T/\mathrm{d}E_R$ is the SHM rate of
Eq.~\eqref{eq:rate} for isotope $T$. We include all nine naturally
occurring xenon isotopes with their relative abundances and the Helm
form factor.
 Since the cross section in Eq.~\eqref{eq:main-iso} is
proportional to $\lambda^2 = 1.7\times10^{-6}\,\mu$ with
\begin{equation}
\mu \equiv \sin^2\theta\,,
\label{eq:poi}
\end{equation}
the entire spectrum scales linearly with the parameter of interest $\mu$.
For the benchmark Eq.~\eqref{eq:bench}, integrating
Eq.~\eqref{eq:obs} over the ROI window, for an exposure
$M=2.84\ \mathrm{t\,yr}$, gives the expected yield
\begin{equation}
N_\chi(\mu) = \mu\,N_{\rm ROI}\,.
\label{eq:Nchi}
\end{equation}
The corresponding differential spectra are shown
in Fig.~\ref{fig:spec}. For the benchmark
$\delta$, the two terms in
Eq.~\eqref{eq:vmin} nearly cancel, so the candidate lies well inside
the recoil band.

\subsection{Extended unbinned likelihood and Monte Carlo}
\label{subsec:like}

\begin{figure}[htbp]
  \centering
  \includegraphics[width=\columnwidth]{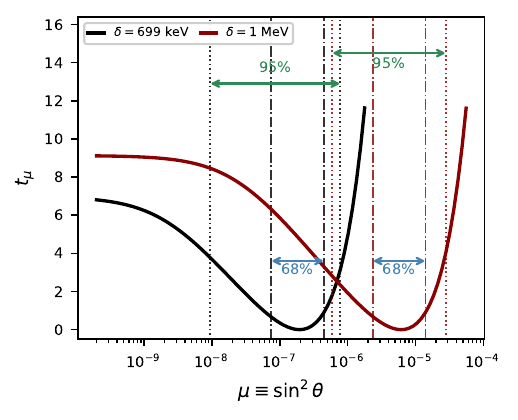}
  \caption{Profile likelihood ratio $t_\mu$ versus signal strength
  $\mu=\sin^2\theta$ for the $\delta=699\keV$ (black) and $\delta=1\MeV$
  (red) benchmark spectra. Vertical dash-dotted and dotted lines show the
  68\% and 95\% intervals, respectively, from Table~\ref{tab:delta}.}
  \label{fig:prof}
\end{figure}

\begin{figure*}[t]
  \centering
  \includegraphics[width=0.89\textwidth]{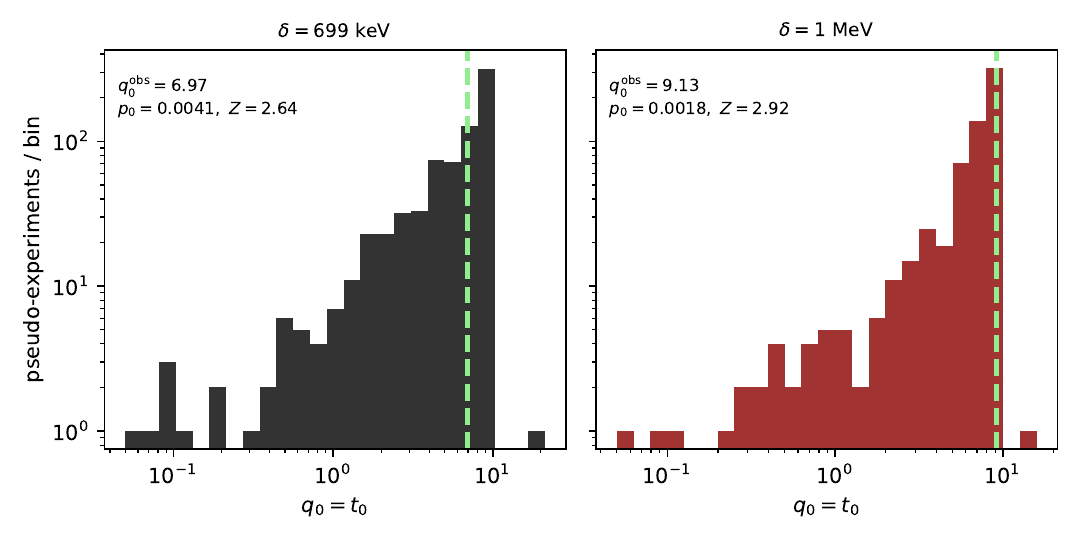}
  \caption{Distribution of the background-only statistic $q_0=t_0$ over
  $10^5$ pseudo-experiments on a logarithmic count scale.
  Only $q_0>0.05$ is plotted. The panels show $\delta=699\keV$ (left) and $\delta=1\MeV$
  (right) benchmark spectra. The green dashed line marks the observed value
  $q_0^{\rm obs}=t_0^{\rm obs}$ of the corresponding analysis.}
  \label{fig:q0}
\end{figure*}

The model comprises a signal component with the reconstructed spectrum of
Eq.~\eqref{eq:obs}
and the expected yield $N_\chi(\mu)$ of Eq.~\eqref{eq:Nchi}, and a flat
background over the window $\Delta E'$ with expected count $\beta B$;
$B$ is the background estimate and $\beta$ a normalization factor. The only nuisance parameter is $\beta$, constrained to its
central value $\beta_c$ with relative Gaussian width $\sigma_\beta$. Following
Ref.~\cite{lmclandscape}, we take $B=0.01$ events and
$\sigma_\beta=7.5\%$. The extended unbinned likelihood is
\begin{equation}
\begin{aligned}
L(\mu,\beta;\beta_c)={}&
\frac{e^{-(N_\chi+\beta B)}}{n!}
\prod_{j=1}^{n}
\left[\,M\,\left.\frac{\mathrm{d}R}{\mathrm{d}E'}\right|_{E'_j}
\;+\;\frac{\beta B}{\Delta E'}\,\right]\\
&\times\frac{e^{-(\beta-\beta_c)^{2}/2\sigma_\beta^{2}}}
{\sqrt{2\pi}\,\sigma_\beta}\,.
\end{aligned}
\label{eq:like}
\end{equation}
Here $M$ is the exposure, $\beta B/\Delta E'$ is the flat background
density, and the same $B$
enters the Poisson mean and the density, as required for a normalized
background. The factor $1/n!$ is independent of the parameters and drops
out of every ratio below. For the observed event, LZ230616 with $n=1$ and
$E'_1=248\keV$, $\beta_c=1$.

The inference is based on the profile likelihood ratio. For $\mu\geq0$
and $\beta\geq0$
\begin{equation}
t_\mu \equiv 2\Big[-\ln L\!\left(\mu,\hat{\hat\beta}(\mu)\right)
+\ln L\!\left(\hat\mu,\hat\beta\right)\Big]\ \geq\ 0\,,
\label{eq:tmu}
\end{equation}
where the constrained maximum at the tested signal strength $\mu$,
\begin{equation}
\hat{\hat\beta}(\mu)
=\operatorname*{arg\,max}_{\beta\geq0}\ \ln L\!\left(\mu,\beta;\beta_c\right),
\label{eq:bbhat}
\end{equation}
and the unconditional maximum over both parameters,
\begin{equation}
\left(\hat\mu,\hat\beta\right)
=\operatorname*{arg\,max}_{\mu\geq0,\ \beta\geq0}\
\ln L\!\left(\mu,\beta;\beta_c\right),
\label{eq:fullhat}
\end{equation}
The first term of Eq.~\eqref{eq:tmu} is the largest
log-likelihood attainable once $\mu$ is held fixed at the tested value
and only the background normalization is adjusted, subject to the
Gaussian constraint of Eq.~\eqref{eq:like} centered at $\beta_c$. The
second term is the global, unconstrained maximum. The difference
therefore measures the penalty for imposing the
hypothesis $\mu$ in place of the value $\hat\mu$ preferred by the data:
it vanishes at $\mu=\hat\mu$ and grows as the reconstructed spectrum of
the tested hypothesis departs from the observed event and from the
background expectation.
With one observed event the asymptotic $\chi^2$ approximation need not
apply~\cite{cowan11}, so the reference distribution of $t_\mu$ is
obtained from pseudo-experiments. Each pseudo-experiment at a tested
signal strength $\mu$ is generated and analyzed in three steps.
\begin{list}{$\bullet$}{\setlength{\leftmargin}{8pt}%
\setlength{\rightmargin}{2pt}\setlength{\labelsep}{0.5em}%
\setlength{\itemindent}{0pt}\setlength{\listparindent}{0pt}}
\item Draw the center of the background constraint from
\begin{equation}
\beta_c = \max\left[1 + \sigma_\beta z,\ 0\right],
\qquad z \sim \mathcal{N}(0, 1)\,,
\label{eq:bhatc}
\end{equation}
form the mean signal and background counts
$\lambda_s=\mu N_{\rm ROI}$ and $\lambda_b=\beta_c B$, and draw the
multiplicity $n\sim\mathrm{Poisson}(\lambda_s+\lambda_b)$, with no
upper bound. For $n=0$ the pseudo-experiment contains no events.
\item Draw the energies. Each of the $n$ events is independently
assigned to the signal or the background by a Bernoulli draw with the
signal probability $\lambda_s/(\lambda_s+\lambda_b)$ and the background
probability $\lambda_b/(\lambda_s+\lambda_b)$. Signal energies
are drawn from the cumulative distribution of the smeared shape
Eq.~\eqref{eq:obs} by the inverse-transform method, and background
energies are drawn uniformly over the ROI window.
\item Analyze the generated pseudo-experiment with the likelihood of
Eq.~\eqref{eq:like}, with the constraint centered at the $\beta_c$ drawn
in the first step: $t_\mu^{\rm toy}$ follows from
Eqs.~\eqref{eq:tmu} and~\eqref{eq:bbhat} at the tested $\mu$, with the
maximizations performed numerically.
\end{list}
Each pseudo-experiment is thus constrained by the rate with which it
was generated, which replaces the fixed constraint center used in earlier
Monte Carlo studies of this observable~\cite{lmclandscape}.

For each tested $\mu$, with $N_{\rm toy}=2\times10^{4}$
pseudo-experiments,
\begin{align}
p_\mu &=
\frac{1}{N_{\rm toy}}\sum_{k=1}^{N_{\rm toy}}
\Theta\!\left(t_\mu^{\rm toy}(k)-t_\mu^{\rm obs}\right)\,,
\label{eq:pmu}\\
\mu\ \text{retained at CL}\ &\iff\ p_\mu>1-\mathrm{CL}\,.
\label{eq:accept}
\end{align}
For the local significance we use $N_0=10^{5}$ background-only
($\mu=0$) pseudo-experiments,
\begin{align}
q_0 &\equiv t_0\,,\qquad
p_0 = \frac{1}{N_0}\sum_{k=1}^{N_0}
\Theta\!\left(q_0^{\rm toy}(k)-q_0^{\rm obs}\right),
\label{eq:q0}\\
Z &= \Phi^{-1}(1-p_0)\,,
\label{eq:Z}
\end{align}
with $\Theta$ the unit step function and $\Phi$ the standard normal cumulative distribution function.

\section{Results}
\label{sec:results}

Figure~\ref{fig:prof} shows the observed $t_\mu$ as a function of $\mu$
for the reference splitting $\delta=699\keV$ (black) and the
$\delta=1\MeV$ case (red). The best fit corresponds to roughly one expected
signal event in the window. Both profiles are smooth with a single
minimum: flat near $\hat\mu$ and rising toward small $\mu$,
where a vanishing signal can hardly accommodate the event. The
horizontal lines with arrows mark the 68\% and 95\% confidence
intervals implied by the Monte Carlo simulation and summarized in
Table~\ref{tab:delta}. Its zero-signal value $t_0^{\rm obs}$
provides the observed evidence statistic discussed below.

\begin{table}[!t]
\caption{Results for both splittings within the ROI. The intervals
are the 68\% and 95\% confidence levels (CL) retained through the
Monte Carlo simulation of Eqs.~\eqref{eq:pmu} and~\eqref{eq:accept},
and $Z$ follows from Eqs.~\eqref{eq:q0} and~\eqref{eq:Z}.}
\label{tab:delta}
\centering
\begin{ruledtabular}
\setlength{\tabcolsep}{5pt}
\begin{tabular}{@{}lcc@{}}
 & $\delta=699\keV$ & $\delta=1\MeV$ \\
\hline
$\sin\hat\theta=\sqrt{\hat\mu}$ & $4.43\times10^{-4}$ & $2.48\times10^{-3}$ \\
$\sin\theta$ (68\%) & $(2.7$--$6.7)\times10^{-4}$ & $(1.5$--$3.7)\times10^{-3}$ \\
$\sin\theta$ (95\%) & $(0.97$--$8.8)\times10^{-4}$ & $(0.77$--$5.3)\times10^{-3}$ \\
$t_0^{\rm obs}$ & $6.97$ & $9.13$ \\
$Z$ & $2.64$ & $2.92$ \\
$\tau_{\chi_2}(\hat\mu)$ [s] & $1.3\times10^{29}$ & $1.7\times10^{26}$ \\
\end{tabular}
\end{ruledtabular}
\end{table}

The decay $\chi_2\to\chi_1 e^+e^-$ remains kinematically forbidden,
and at fixed mixing the two-photon width $\chi_2\to\chi_1 \gamma \gamma$ grows steeply 
with $\delta^9$. As long as the $\chi_2$ lifetime remains far
above $\tau_U$, the benchmark retains its quasi-stable
two-component character~\cite{endo2026}.

For a larger splitting, $\delta=1\MeV$, the maximum of the recoil energy spectrum shifts towards the 
$E' \simeq 248$~keV   (Fig.~\ref{fig:spec}), 
so  the accepted yield $N_{\rm ROI}$ drops by more than an order of magnitude, and
the fitted $\mu$ increases accordingly, with $\hat\mu N_{\rm ROI}\simeq1$ in both cases
(Table~\ref{tab:delta}).

Figure~\ref{fig:q0} displays the distribution of $q_0=t_0$ over the
background-only pseudo-experiments for each benchmark spectrum. Most
pseudo-experiments contain no events and give $q_0=0$. The positive
tail arises from pseudo-experiments with one or more events whose
energies favor a nonzero signal. The observed tail probabilities give the local
significances of Table~\ref{tab:delta}, i.e.\ a
$2.6$--$2.9\sigma$ local excess of the candidate over the
background-only expectation. The value of the excess lies in the compatibility of the spectral
shape with the exothermic interpretation, and it motivates the
complementary tests outlined in Sec.~\ref{sec:bench}.

\section{Conclusions}
\label{sec:conc}

We have examined whether exothermic scattering $\chi_2 A\to\chi_1 A$ in a
scalar-portal model with two Majorana states can account for the
high-energy nuclear-recoil candidate LZ230616 reported by the LZ
Collaboration. For the benchmark with $m_\chi=63.67\GeV$,
$m_\phi=0.637\GeV$ and $g_{12}=0.6067$, the thermal relic abundance
matches the observed dark matter density and the excited state is
effectively stable on detector scales, with lifetimes far exceeding the
age of the Universe $\tau_U$, $\tau_{\chi_2}=1.3\times10^{29}\,\mathrm{s}$ at
$\delta=699\keV$ and $\tau_{\chi_2}=1.7\times10^{26}\,\mathrm{s}$ at
$\delta=1\MeV$.

Fitting the scalar mixing $\mu=\sin^2\theta$ to the single candidate
event with a profile-likelihood ratio and a Gaussian-constrained flat
background, with Monte Carlo simulations, yields the
best-fit mixing and the corresponding confidence ranges at both
splittings, quoted in Table~\ref{tab:delta}:
$\sin\hat\theta=4.43\times10^{-4}$ at $\delta=699\keV$ and
$\sin\hat\theta=2.48\times10^{-3}$ at $\delta=1\MeV$. The larger splitting prefers a
substantially larger mixing, while in both cases the best fit
corresponds to about one expected signal event in the analysis
window. The local significances over the background-only hypothesis
are $Z=2.64$ and $Z=2.92$ for $\delta=699\keV$ and
$1\MeV$, respectively.

\begin{acknowledgments}
The authors are grateful to N.~V.~Krasnikov, A.~G.~Panin, and M.~Y.~Kuznetsov for useful discussions.
The work of I.V. and D.K. was supported by the Foundation for the
Advancement of Theoretical Physics and Mathematics ``BASIS''
(Project No.\ 24-1-2-11-2 and No.\ 24-1-2-11-1).
\end{acknowledgments}

\section*{Statement on the use of AI}
The AI assistants (Qwen3.8-Flash-Next, ChatGPT Astra 6) were
used in the preparation of this manuscript. All derivations, code, numerical
results, and text were reviewed and verified by the authors, who take
full responsibility for the content of this manuscript.

\bibliographystyle{apsrev4-2t}
\bibliography{refs}
\end{document}